\pdfoutput=1
\documentclass[10pt,conference]{IEEEtran}
\IEEEoverridecommandlockouts
\usepackage{cite}
\usepackage[T1]{fontenc}
\usepackage[utf8]{inputenc}
\usepackage{graphicx}
\usepackage{amssymb}
\usepackage{amsmath}
\usepackage[caption=false,font=footnotesize]{subfig}
\usepackage{stfloats}
\usepackage{microtype}
\usepackage{balance}
\usepackage{algorithm}
\usepackage{algpseudocode}
\usepackage{booktabs}
\usepackage{multirow}
\usepackage{xspace}
\usepackage{bm}
\usepackage{upgreek}
\usepackage{fancyref}

\algrenewcommand\algorithmicindent{0.7em}

\newcommand{\safemath}[2]{\newcommand{#1}{\ensuremath{#2}\xspace}}
\safemath{\Tran}{\textnormal{T}}
\safemath{\Herm}{\textnormal{H}}
\safemath{\opC}{\mathbb{C}}
\safemath{\opR}{\mathbb{R}}
\safemath{\fs}{f_{\textnormal{s}}}
\safemath{\Ts}{T_{\textnormal{s}}}
\safemath{\bma}{\mathbf{a}}
\safemath{\bmh}{\mathbf{h}}
\safemath{\bms}{\mathbf{s}}
\safemath{\bmw}{\mathbf{w}}
\safemath{\bmy}{\mathbf{y}}
\safemath{\bmz}{\mathbf{z}}
\safemath{\bmzero}{\mathbf{0}}
\safemath{\bmtheta}{\bm{\theta}}
\safemath{\bI}{\mathbf{I}}
\safemath{\bJ}{\mathbf{J}}
\safemath{\bP}{\mathbf{P}}
\safemath{\bR}{\mathbf{R}}
\safemath{\bU}{\mathbf{U}}
\safemath{\bZ}{\mathbf{Z}}
\safemath{\bPhi}{\mathbf{\Upphi}}

\newcommand*{\fancyreftbllabelprefix}{tbl}
\frefformat{vario}{\fancyrefseclabelprefix}{Sec.~#1}
\frefformat{vario}{\fancyreffiglabelprefix}{Fig.~#1}
\frefformat{vario}{\fancyreftbllabelprefix}{Tbl.~#1}

\AddToHook{para/end}{\looseness=-1 }
\makeatletter
\g@addto@macro\normalsize{%
  \setlength\abovedisplayskip{5pt plus 2pt minus 1pt}%
  \setlength\belowdisplayskip{5pt plus 2pt minus 1pt}%
  \setlength\abovedisplayshortskip{3pt plus 1pt}%
  \setlength\belowdisplayshortskip{3pt plus 1pt}%
}
\makeatother

\begin{document}

\title{Multi-Antenna Chirp Spread Spectrum NOMA: Joint Detection and Synchronization at Ultra-Low SNR}

\author{%
    \IEEEauthorblockN{António Barros and Christoph Studer}
    \IEEEauthorblockA{\em ETH Zurich, Switzerland; email: amaiabarros@ethz.ch and studer@ethz.ch}
    \thanks{This work was supported in part by the European Commission within the context of the project 6G-REFERENCE (6G Hardware Enablers for Cell Free Coherent Communications and Sensing), funded under EU Horizon Europe under Grant 101139155.}
    \thanks{The authors used Anthropic's Claude Opus 5.5 during preparation of this manuscript for language and grammar editing.}
}
\IEEEaftertitletext{\vspace{-18pt}}
\maketitle

\begin{abstract}
Detecting and synchronizing weak transmissions amid collisions and interference is a foundational problem in wireless communications, spanning a wide range of applications such as low-power wide-area networks (LPWANs) for massive IoT.
Chirp-spread-spectrum (CSS) is a common enabler of LPWANs, but existing CSS collision-resolution methods predominantly rely on incidental differences in power, timing, or frequency between users at single-antenna receivers, which limits their scalability. We propose a scalable multi-antenna CSS framework that jointly exploits time, frequency, and space for user separation and interference rejection, with a dedicated alternating up-down chirp preamble that makes timing and frequency offsets jointly resolvable and enables a fast FFT-based coarse search for candidate users. Our framework can handle tens of colliding users, and is robust to the near-far problem and strong wideband interference. At an ultra-low SNR of $\bf -15$\,dB with $\bf 16$ colliding users and $\bf 16$ receive antennas, it achieves a missed detection probability of $\bf 6.2\times 10^{-4}$ at $\bf 10^{-2}$ false alarms per detection step and a channel-estimation NMSE of $\bf -13.5$\,dB.
\end{abstract}

\section{Introduction}

Detecting new transmissions and recovering their timing offset (TO) and frequency offset (FO), i.e., detection and synchronization, remain challenging in low-power wide-area networks (LPWANs). These networks connect low-power, low-complexity nodes over long distances in unlicensed bands and commonly use grant-free uplink access to reduce energy consumption and signaling overhead. Devices can therefore transmit in the same band at unpredictable times, alongside interference from coexisting systems. Existing protocols limit collisions and the impact of interference by keeping channel occupancy low, e.g., through low duty cycles and transmissions spread over several channels, and rely on repeated transmissions or forward error correction (FEC) to recover packets that are still corrupted. However, this comes at the cost of low data rates and limits the number of devices that a receiver can serve.

Next-generation IoT networks---including non-terrestrial networks envisioned for 6G---aim to support hundreds or even thousands of low-cost devices at a single receiver, beyond what low channel occupancy alone can support. The receiver must then be able to resolve multiple collisions among signals that may arrive well below the noise floor and may also be corrupted by in-band interference, placing stringent requirements on detection and synchronization that existing methods do not meet.

\subsection{Limitations of Existing Methods}

Existing LPWAN protocols each face fundamental limitations that hinder their scalability to emerging scenarios. A standard LoRa receiver, despite operating well below the noise floor, cannot jointly decode two users whose transmissions overlap with the same spreading factor---either the stronger user is captured and the weaker one lost, or, if their powers are comparable, one or both are lost. Sigfox sidesteps the problem via ultra-narrowband channelization, making collisions statistically rare, but at the cost of extremely low bitrate. Finally, mioty (or, more generally, telegram splitting~\cite{Kilian2015TelegramSplitting}) splits each packet into many sub-packets spread in time and frequency and recovers lost ones by error correction, tolerating collisions rather than resolving them, also at a very low bitrate.

Most work on LPWAN collision resolution targets demodulation \cite{Shahid2021CIC, Tong2020CoLoRa, Chen2021AlignTrack, Xia2019FTrack, Wang2019mLoRa} rather than detection and synchronization, with a few exceptions~\cite{Alamos2026LZn, Xhonneux2022TwoUser}. Whatever stage they target, these methods retrofit collision resolution onto the standard LoRa waveform and a single antenna, separating users only by incidental power, timing, or frequency differences. Among multi-antenna approaches, PCube~\cite{Xia2022PCube} detects and synchronizes on each antenna separately, forgoing coherent combining and beamforming for interference suppression, and MaLoRaGW~\cite{Pirayesh2022MaLoRaGW} separates users for detection and synchronization by a spatial projection alone, with unvalidated scaling beyond two antennas.

\subsection{Contributions}

To address these limitations, we propose STAR-JDS (Space-Time-And-fRequency Joint Detection and Synchronization), a novel detection and synchronization framework for chirp spread spectrum (CSS)---which we cast as a form of grant-free non-orthogonal multiple access (NOMA) over time, frequency, and space---that resolves multi-user collisions, suppresses wideband interference, and is robust to the near-far problem. STAR-JDS jointly exploits the TOs and FOs between users, made jointly resolvable through an alternating up-down chirp preamble, together with spatial processing at a multi-antenna receiver. Unlike the methods above, STAR-JDS is a preamble--receiver co-design, resolving collisions at detection and synchronization rather than at demodulation, handling tens of colliding users at ultra-low SNR and under strong wideband interference, and providing TO, FO, and channel estimates for each user. We show that it reduces missed detections by up to three orders of magnitude relative to multi-antenna LoRa receivers, with more accurate TO and FO estimates, and that its performance degrades gracefully with the number of users, the user SNR spread, and the interference power. In the harshest cases tested, its missed detection probability remains moderate, reaching $12\%$ with $128$ users, $3\%$ at a spread of $20$\,dB, and $19\%$ with a continuous interferer $40$\,dB above each user. STAR-JDS also readily accommodates a longer preamble or a larger array; we show how the former extends its operating range to lower SNRs.

\section{System Model}
\label{sec:system_model}

We consider a receiver equipped with an $M$-antenna uniform rectangular array (URA) that simultaneously observes $K$ uncoordinated single-antenna transmitters, each broadcasting the same known CSS preamble, plus $J \geq 0$ wideband interferers. All transmitters share the same spreading factor $\textnormal{SF}$ and bandwidth~$B$, with a symbol alphabet of size $N = 2^{\textnormal{SF}}$. Critical sampling is assumed throughout, i.e., $\fs = B$ and the symbol duration is $\Ts = N / B$.

\subsection{CSS Preamble}

A CSS symbol with index $s \in \{0, \dots, N-1\}$ and chirp type $d \in \{+1, -1\}$ has duration $\Ts$ and baseband waveform $x_{s,d}(t) = e^{j\varphi_{s,d}(t)}$, $t \in [0,\, \Ts)$, with instantaneous phase
\begin{align}
    \varphi_{s,d}(t) = 2\pi \left( d\, \frac{B}{2\Ts}\, t^2 + c_{s,d}(t)\, t \right)\!,
    \label{eq:css_phase}
\end{align}
where $d = +1$ denotes an up-chirp and $d = -1$ a down-chirp, and the piecewise frequency offset
\begin{align}
    c_{s,d}(t) = \begin{cases} B(s/N - 1/2), & t < t_{s,d} \\ B(s/N - 1/2 - d), & t \geq t_{s,d}, \end{cases}
    \label{eq:css_fold}
\end{align}
accounts for the frequency wrap at $t_{s,d}$, which equals $(N-s)/B$ for an up-chirp and $s/B$ for a down-chirp. Each preamble consists of $N_\textnormal{p}$ such symbols with known indices $s_0, \dots, s_{N_\textnormal{p}-1}$ and alternating chirp types $d_i = (-1)^i$. The preamble waveform is
\begin{align}
    p(t) = \sum_{i=0}^{N_\textnormal{p} - 1} x_{s_i, d_i}(t - i\Ts), \quad t \in [0,\, N_\textnormal{p} \Ts),
    \label{eq:preamble}
\end{align}
where each term $x_{s_i, d_i}(t - i\Ts)$ is supported on $[i\Ts, (i+1)\Ts)$ and zero elsewhere. Phase continuity across symbol boundaries is guaranteed by the CSS modulation structure.

\subsection{Received Signal}

\looseness=-1 We assume a narrowband, block-fading line-of-sight (LoS) channel: each user $k$'s channel is fully described by a complex gain $\beta_k$ multiplied by the array response vector $\bma_k \in \opC^M$, giving the channel vector $\bmh_k = \bma_k \beta_k$. Both $\beta_k$ and $\bma_k$ are constant over the preamble duration. The baseband signal at the $M$-antenna receiver, sampled at rate $\fs = B$, is then modeled as
\begin{align}
    \bmy[n] &= \sum_{k=1}^{K} \bma_k \beta_k \, p\!\left(\frac{n - \tau_k}{\fs}\right) e^{j2\pi \nu_k n / N} \nonumber \\
    &\quad + \sum_{j=1}^{J} \bma_j' w_j[n] + \bmz[n].
    \label{eq:rx_signal}
\end{align}
Here, $p(t)$ is the preamble waveform defined in \eqref{eq:preamble}, $\tau_k \in \opR^+$ is the arrival time normalized to the sampling period $1/\fs$ (in samples), and $\nu_k \in \opR$ is the FO normalized to the frequency spacing $B/N$ of adjacent CSS symbols (in bins), accounting for both the carrier frequency offset (CFO) and Doppler shift.
The second term models $J$ wideband interferers that transmit in bursts, with i.i.d.\ $w_j[n] \sim \mathcal{CN}(0, \sigma_j^2)$ during a burst and $w_j[n] = 0$ otherwise, each with its own array response vector $\bma_j' \in \opC^M$. Finally, $\bmz[n] \sim \mathcal{CN}(\bmzero, N_0 \mathbf{I}_M)$ models i.i.d.\ thermal noise. The TO $\tau_k$ and FO $\nu_k$ are likewise constant over the preamble duration. As the array response vectors have unit-modulus entries, the SNR of user $k$ and the interference-to-noise ratio (INR) of interferer $j$ at each antenna are $|\beta_k|^2 / N_0$ and $\sigma_j^2 / N_0$, respectively.

\section{Proposed Algorithm}
\label{sec:algorithm}

STAR-JDS aims to detect as many user transmissions as possible for any given false alarm rate, and to accurately estimate each detected user's TO $\tau_k$, FO $\nu_k$, and channel $\bmh_k$. To this end, it slides a window of $N_\textnormal{p} N$ samples across the received signal $\bmy[n]$ in \eqref{eq:rx_signal}, advancing by $N$ samples (one symbol period) at a time, so that the $\ell$th window, $\ell = 1, 2, \dots$, spans samples $\ell N$ through $(\ell + N_\textnormal{p})N - 1$. We refer to the processing of one window as a detection step, which comprises two stages. A fast coarse stage first screens the joint beam-TO-FO space by non-coherent energy detection and produces a set of candidate users with coarse TO and FO estimates. This set should include the genuine users, at the expense of a potentially high false alarm rate. A fine stage then confirms the presence of genuine users among these candidates, refines their TO and FO to sub-sample and sub-bin precision, and estimates their channels. Finally, the detected signals are removed by successive interference cancellation (SIC) to improve the detection of weaker users in subsequent detection steps. For reference, Algorithm~\ref{alg:star_jds} summarizes the processing of one window and lists the subsection that details each step.

\subsection{Coarse Synchronization Stage}
\label{sec:coarse}

The coarse stage takes the $\ell$th window of the received signal and outputs the set $\mathcal{C}_\ell$ of candidate users, each with coarse TO and FO estimates, a score, and the beam in which it was found.

\subsubsection{Beamforming and Dechirping}
\label{sec:coarse_dechirp}

We first beamform the received signal toward a fixed set of directions, which divides the angular domain into sectors. This separates users in different sectors, confines the impact of an interferer to the sectors around its direction of arrival, and increases the SNR of each user by up to the beamforming gain. The resulting signals are then dechirped, as in conventional CSS receivers. For each beamforming vector $\bmw_q \in \opC^M$ of a codebook $\{\bmw_q\}_{q=1}^{Q}$ of unit-norm vectors that uniformly cover the visible hemisphere, we form the beamformed signal $y_q[n] = \bmw_q^\Herm \bmy[\ell N + n]$, $n = 0, \dots, N_\textnormal{p} N - 1$. For each beam $q$ and preamble symbol $i = 0, \dots, N_\textnormal{p} - 1$, we extract the $N$ samples of symbol $i$, multiply them by the conjugate of a reference chirp $x_{0, d_i}^*(t)$ (symbol~$0$ with matching chirp type), and apply an $N$-point DFT:
\begin{align}
    Z_q[i, b] = \frac{1}{\sqrt{N}} \sum_{n=0}^{N-1} y_q[iN + n] \cdot x_{0, d_i}^*\!\!\left(\frac{n}{\fs}\right) e^{-j2\pi bn / N},
    \label{eq:dechirp_fft}
\end{align}
for $b = 0, \dots, N-1$.

\begin{algorithm}[t]
\caption{STAR-JDS processing of the $\ell$th window.}
\label{alg:star_jds}
\algtext*{EndFor}\algtext*{EndIf}
\begingroup\small
\begin{algorithmic}[1]
\For{each beam $q = 1, \dots, Q$} \Comment{coarse stage}
    \State Beamform and dechirp the signal: $Z_q[i, b]$ via \eqref{eq:dechirp_fft} \Comment{\ref{sec:coarse_dechirp}}
    \State Compute the scores $S_q(\tau, \nu)$ via \eqref{eq:score} \Comment{\ref{sec:coarse_scoring}}
    \State Extract $K_\textnormal{c}$ peaks, suppressing ambiguity ridges \Comment{\ref{sec:coarse_peaks}}
    \State Add the crossings of these ridges as candidates \Comment{\ref{sec:coarse_crossings}}
\EndFor
\State Merge all candidates into $\mathcal{C}_\ell$, without duplicates \Comment{\ref{sec:coarse_dedup}}
\For{each candidate $k$ in $\mathcal{C}_\ell$ with $S_k^\textnormal{c} \geq \gamma_\textnormal{c}$} \Comment{fine stage}
    \State Pre-compensate the coarse TO and FO via \eqref{eq:precomp} \Comment{\ref{sec:fine_precomp}}
    \State Flag interference-active symbols via \eqref{eq:interference_detection} \Comment{\ref{sec:fine_flagging}}
    \State Estimate the residual covariance matrix $\bR_k$ \Comment{\ref{sec:fine_covariance}}
    \State Select the SOI bins $\mathcal{B}_i$ \Comment{\ref{sec:fine_bins}}
    \State Beamform, with MVDR on flagged symbols: $\bmz_k^\textnormal{bf}$ \Comment{\ref{sec:fine_beamforming}}
    \State Refine $(\hat{\tau}_k, \hat{\nu}_k)$ from $\bmz_k^\textnormal{bf}$ via \eqref{eq:mf_fd}--\eqref{eq:gn_step} \Comment{\ref{sec:fine_refinement}}
    \State Re-score the candidate: $\Lambda_k^\textnormal{det}$ via \eqref{eq:detection_score} \Comment{\ref{sec:fine_scoring}}
    \If{$\Lambda_k^\textnormal{det} \geq \gamma_\textnormal{f}$ and $(\hat{\tau}_k, \hat{\nu}_k)$ lies inside $\mathcal{G}$}
        \State Estimate $\hat{\bmh}_k$ via \eqref{eq:h_free}; add to $\mathcal{D}_\ell$ \Comment{\ref{sec:fine_channel}}
    \EndIf
\EndFor
\State Deduplicate $\mathcal{D}_\ell$ by NMS, also against $\mathcal{D}_{\ell-1}$ \Comment{\ref{sec:fine_dedup}}
\State Subtract the detections with $\Lambda_k^\textnormal{det} \geq \gamma_\textnormal{s}$ via \eqref{eq:td_sic} \Comment{\ref{sec:fine_subtraction}}
\end{algorithmic}
\endgroup
\end{algorithm}

\subsubsection{Integer TO-FO Scoring}
\label{sec:coarse_scoring}

\begin{figure}[t]
    \centering
    \includegraphics[width=\columnwidth]{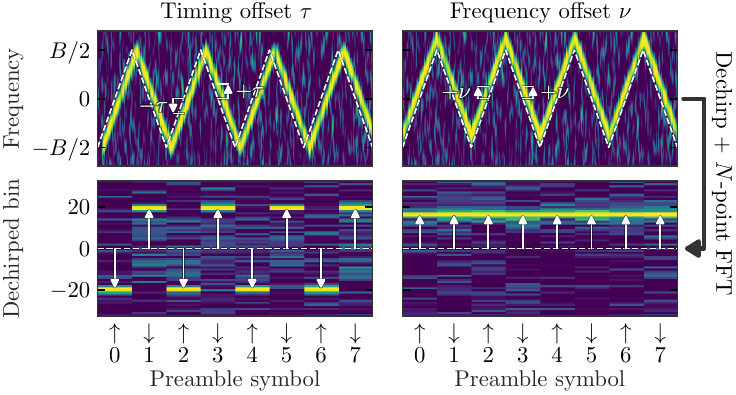}
    \caption{Effect of a TO (left) and an FO (right) on an alternating up-down chirp preamble. Top: received signal. Bottom: dechirped spectra. Dashed lines mark the offset-free preamble. A TO shifts up-chirp~($\uparrow$) and down-chirp~($\downarrow$) peaks in opposite directions, whereas an FO shifts all peaks in the same direction.}
    \label{fig:offsets}
\end{figure}

We then score TO-FO hypotheses in each beam, treating every beam as an independent source of candidates. Within a beam, users are separated by their TO and FO. For a single user with symbol index $s_i$, TO $\tau$ (in samples), and FO $\nu$ (in bins), the energy of $Z_q[i, b]$ is expected to peak at the bin
\begin{align}
    b_i(\tau, \nu) = \left(s_i + \nu - d_i \cdot \tau \right) \bmod N,
    \label{eq:expected_bin}
\end{align}
so that a TO shifts the peaks of up-chirps ($d_i = +1$) and down-chirps ($d_i = -1$) in opposite directions, whereas an FO shifts them in the same direction, as \fref{fig:offsets} illustrates. Each TO-FO pair thus leaves a distinct energy pattern in the dechirped spectra across the preamble symbols, which serves as the signature of a user. To score a TO-FO hypothesis $(\tau, \nu)$, we compute $P_q[i, b] = |Z_q[i, b]|^2$ and evaluate the score:
\begin{align}
    S_q(\tau, \nu) = \sum_{i=0}^{N_\textnormal{p} - 1} \frac{P_q\!\left[i,\, b_i(\tau, \nu)\right]}{\hat{N}_{0,q}[i]},
    \label{eq:score}
\end{align}
where $\hat{N}_{0,q}[i]$ is a per-beam estimate of the noise floor on symbol $i$. Under the noise-only hypothesis $H_0$, the beamformed power $P_q[i, b]$ is exponentially distributed with median $N_0 \ln 2$, so we estimate the noise power $N_0$ from the median across bins as $\hat{N}_{0,q}[i] = \operatorname{median}_{b} P_q[i, b] / \ln 2$~\cite{GallyasSanhueza2023Blind}. This median-based normalization provides robustness to wideband interference that is not suppressed by beamforming. While a user signal occupies only a few of the $N$ bins of a symbol and barely affects $\hat{N}_{0,q}[i]$, a wideband interferer covers most of the band and raises it above the thermal noise level. Symbols contaminated by interference are thus automatically downweighted, which prevents the false alarm rate from being inflated across the TO-FO grid.

We evaluate \eqref{eq:score} for the integer TOs $\tau \in \{-N/2, \dots, N/2 - 1\}$ relative to the start of the window, so that consecutive windows cover every arrival time once, and the integer FOs $|\nu| \leq \nu_\textnormal{max}$, where $\nu_\textnormal{max}$ is the largest expected FO, set by the maximum CFO and Doppler shift. This evaluation produces a two-dimensional heatmap per beam (\fref{fig:candidates}(a)) and only requires indexing into $P_q$ and summing, which makes it inexpensive and highly parallelizable. In the next two steps, we extract candidate users from this heatmap, each represented by a TO-FO pair.

\subsubsection{Peak Extraction}
\label{sec:coarse_peaks}

A user at $(\tau_0, \nu_0)$ is expected to yield a high score for that hypothesis, but also for all other TO-FO combinations that match its up- or down-chirp symbols alone---each scoring roughly $S_q(\tau_0, \nu_0)/2$. This produces X-shaped ambiguity ridges in the heatmap, as shown in \fref{fig:candidates}(a), along the two diagonals through $(\tau_0, \nu_0)$. To avoid mistaking these ridges for users, we extract the heatmap peaks one at a time and suppress the ridges of each extracted peak, which lie in the set
\begin{align}
    \mathcal{M}(\tau_0, \nu_0) = \big\{(\tau, \nu) :\; &d_\textnormal{circ}(\nu - \tau,\, \nu_0 - \tau_0) \leq G \text{ or} \nonumber \\
    &d_\textnormal{circ}(\nu + \tau,\, \nu_0 + \tau_0) \leq G \big\},
    \label{eq:suppression_set}
\end{align}
where $d_\textnormal{circ}(x, y) = \min((x - y) \bmod N,\, (y - x) \bmod N)$ is the circular distance and the guard width $G$ is set to $2.5$ bins. At iteration $r$, we identify the peak $(\tau_r, \nu_r)$ $= \arg\max_{(\tau,\nu)} S_q(\tau, \nu)$, record it as a candidate, and set $S_q(\tau, \nu) \leftarrow 0$ for all $(\tau, \nu) \in$ $\mathcal{M}(\tau_r, \nu_r)$. This is repeated until $K_\textnormal{c}$ peaks are extracted per beam (\fref{fig:candidates}(b)).

\subsubsection{Ridge-Crossing Candidates}
\label{sec:coarse_crossings}

\begin{figure}[t]
    \centering
    \captionsetup[subfloat]{captionskip=3pt,farskip=0pt}
    \hspace*{31.17bp}\subfloat[]{\makebox[67.46bp][r]{\includegraphics[scale=0.9963]{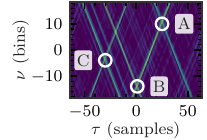}}}%
    \subfloat[]{\includegraphics[scale=0.9963]{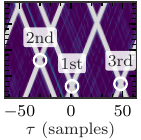}}%
    \subfloat[]{\includegraphics[scale=0.9963,trim=0 0 17.64bp 0,clip]{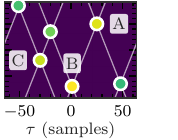}}\hspace*{17.57bp}
    \caption{Coarse candidate extraction in a beam with users A, B, and C. (a)~Score heatmap $S_q(\tau, \nu)$, where user~A lies on a ridge of user~B. (b)~Heatmap after extracting three peaks, with the suppressed ridges in gray; extracting the 1st peak, user~B, also suppresses user~A, the case addressed in \fref{sec:coarse_crossings}. (c)~The final candidate set of peaks and ridge crossings, one of which recovers user~A.}
    \label{fig:candidates}
\end{figure}

The peak extraction alone can miss users, namely those that fall into the suppression set of a stronger user, such as user~A in \fref{fig:candidates}(b)---this is the case whenever $\nu - \tau$ or $\nu + \tau$ of the two users differs by at most $G$. To include them in the candidate set, we add the two ridge crossings of every pair of peaks, where such users are located (\fref{fig:candidates}(c)), yielding up to $K_\textnormal{c}^2$ candidates per beam.

\subsubsection{Deduplication Across Beams}
\label{sec:coarse_dedup}

Since the beams are not orthogonal, the same user may be found in several of them. As a last step, we merge all candidates and deduplicate them, keeping the highest-scoring one per integer TO-FO pair, which also selects the best-matching beam. This yields the candidate set $\mathcal{C}_\ell = \{(\hat{\tau}_k^\textnormal{c}, \hat{\nu}_k^\textnormal{c}, S_k^\textnormal{c}, \bmw_{q_k})\}_{k=1}^{|\mathcal{C}_\ell|}$ with coarse TO and FO estimates $\hat{\tau}_k^\textnormal{c}$ and $\hat{\nu}_k^\textnormal{c}$, coarse score $S_k^\textnormal{c}$, and beamforming vector $\bmw_{q_k}$ for candidate $k$. Hereafter, $k$ indexes candidates rather than users.

\subsection{Fine Synchronization Stage}
\label{sec:fine}

The fine stage takes the subset $\mathcal{C}_\ell^\textnormal{f} \subseteq \mathcal{C}_\ell$ of coarse-stage candidates with $S_k^\textnormal{c} \geq \gamma_\textnormal{c}$, where $\gamma_\textnormal{c}$ is the coarse detection threshold, and outputs the set $\mathcal{D}_\ell$ of detections, each with refined TO and FO estimates, a detection score, and a channel estimate. Each candidate is processed independently, which allows for parallelization across candidates.\footnote{A real-time implementation could exploit this to reduce latency. Raising $\gamma_\textnormal{c}$ processes fewer candidates at the cost of more missed detections.}

\subsubsection{Pre-Compensation}
\label{sec:fine_precomp}

We first pre-compensate the coarse TO and FO of the $k$th candidate in $\mathcal{C}_\ell^\textnormal{f}$, which yields
\begin{align}
  \tilde{\bmy}_k[n] = \bmy[\ell N + \hat{\tau}_k^\textnormal{c} + n] \, e^{-j2\pi \hat{\nu}_k^\textnormal{c} (\hat{\tau}_k^\textnormal{c} + n) / N}
  \label{eq:precomp}
\end{align}
for $n = 0, \dots, N_\textnormal{p} N - 1$, with the phase referenced to the window start $\ell N$. As in \eqref{eq:dechirp_fft}, we then dechirp $\tilde{y}_{k,m}[n]$, the $m$th entry of $\tilde{\bmy}_k[n]$, and apply an $N$-point DFT per symbol, which yields the multi-antenna spectrum $Z_k[m, i, b]$. Owing to coarse estimation errors, the candidate's signal, referred to as the signal of interest (SOI), retains a residual TO and FO that later steps must tolerate. We allow for residuals as large as the peak spacing of the coarse stage permits. Two peaks of a beam lie outside each other's suppression set \eqref{eq:suppression_set} and thus differ by more than $G$ in both $\nu - \tau$ and $\nu + \tau$. On the integer grid, these differences are at least $D = \lfloor G \rfloor + 1 = 3$, which places the peaks at least $D$ samples apart in TO or $D$ bins apart in FO. The allowed residuals thus extend to $\pm D/2 = \pm 1.5$ samples and bins, i.e., halfway to the closest possible peak.

\subsubsection{Interference Flagging}
\label{sec:fine_flagging}

We then flag the symbols that contain wideband interference so that we can restrict interference suppression to those symbols. We first isolate the interference-plus-noise power $P_k^\textnormal{I+N}[i]$ on each symbol $i$ by exploiting the different responses of the signal components to dechirping. A user's chirp becomes a narrowband tone if the reference chirp matches its direction and is spread over the entire bandwidth otherwise, whereas wideband interference and noise remain spread in both cases. The power that neither reference chirp concentrates is therefore the interference-plus-noise power. As in \fref{sec:coarse_scoring}, the median bin power of a dechirped spectrum is insensitive to a few narrowband tones and can thus provide an estimate of the power of its spread components. Let $\mu_k^\uparrow[i]$ and $\mu_k^\downarrow[i]$ denote the medians of $|Z_k[m, i, b]|^2$ over $b$, averaged over $m$, for the up-chirp and down-chirp references $x_{0,+1}$ and $x_{0,-1}$, respectively, and $P_k[i]$ the mean of $|\tilde{y}_{k,m}[iN + n]|^2$ over $n$ and $m$, i.e., the total received power. With $P_k^\uparrow[i]$ and $P_k^\downarrow[i]$ the power of the up-chirps and down-chirps, $\mu_k^\uparrow[i] \approx P_k^\downarrow[i] + P_k^\textnormal{I+N}[i] \ln 2$ and $\mu_k^\downarrow[i] \approx P_k^\uparrow[i] + P_k^\textnormal{I+N}[i] \ln 2$, as the bin powers of interference and noise are exponentially distributed, whereas $P_k[i] = P_k^\uparrow[i] + P_k^\downarrow[i] + P_k^\textnormal{I+N}[i]$. Solving for $P_k^\textnormal{I+N}[i]$ yields
\begin{align}
    \hat{P}_k^\textnormal{I+N}[i] = \frac{\mu_k^\uparrow[i] + \mu_k^\downarrow[i] - P_k[i]}{2 \ln 2 - 1}.
    \label{eq:interference_detection}
\end{align}
We flag symbol $i$ as interference-active if $\hat{P}_k^\textnormal{I+N}[i] \geq 3 N_0$ and $\hat{P}_k^\textnormal{I+N}[i] \geq P_k[i] / 2$, and as interference-inactive otherwise. The first condition rejects noise by requiring an interference power of about $2 N_0$,\footnote{Here, $N_0$ is assumed known; in practice, it can be tracked from the coarse noise-floor estimates $\hat{N}_{0,q}[i]$, excluding interference outliers.} and the second rejects symbols dominated by strong users, since the error of the estimate \eqref{eq:interference_detection} scales with the power of the users' signals.\footnote{In simulations with the setup of \fref{sec:results_baseline}, a symbol fully covered by an interferer $3$\,dB above the noise power is flagged with probability $0.86$, and above $0.98$ from $4$\,dB, whereas fewer than $1\%$ are flagged without interference.}

\subsubsection{Covariance Estimation}
\label{sec:fine_covariance}

To suppress the flagged interference, we then estimate the spatial covariance $\bR_k$ of all non-SOI components. We obtain it as the sample covariance of the spectrum after removing the SOI. Since this removal is cleaner when the SOI is spectrally concentrated, we use the spectrum $Z_k^\textnormal{h}[m, i, b]$, computed as $Z_k[m, i, b]$ but with a Hann window applied to each symbol. We remove the SOI with per-symbol dictionaries $\bPhi_i \in \opC^{N \times r_i}$, whose columns are the dominant left singular vectors of the noise-free preamble spectra, computed as $Z_k^\textnormal{h}[m, i, b]$, over a $7 \times 7$ grid of TOs and FOs within the allowed residuals of $\pm 1.5$ samples and bins (\fref{sec:fine_precomp}).\footnote{A singular vector is dominant if its singular value exceeds $10^{-6}$ times the largest one, which yields $r_i$ between $18$ and $23$ for the preamble of Sec.~\ref{sec:results}.} Since $r_i \ll N$, most dimensions of each symbol remain for estimating $\bR_k$. With $\bmz_{k,m,i}^\textnormal{h} \in \opC^N$ collecting $Z_k^\textnormal{h}[m, i, b]$ over $b$, the residual is given by $\tilde{\bmz}_{k,m,i} = (\bI_N - \bPhi_i \bPhi_i^\Herm)\, \bmz_{k,m,i}^\textnormal{h}$, and stacking it over antennas and symbols into $\tilde{\bZ}_k \in \opC^{M \times N_\textnormal{p} N}$ yields $\bR_k = \tilde{\bZ}_k \tilde{\bZ}_k^\Herm / (N_\textnormal{p} N)$. The $I_\textnormal{c}$ dominant eigenvectors of $\bR_k$ form $\bU_k \in \opC^{M \times I_\textnormal{c}}$, yielding the interference-subspace projector $\bP_{k,\textnormal{I}} = \bU_k \bU_k^\Herm$ and its orthogonal complement $\bP_{k,\perp} = \bI_M - \bP_{k,\textnormal{I}}$, which we later use for channel estimation.

\subsubsection{Bin Selection}
\label{sec:fine_bins}

Next, we isolate the SOI from the co-channel users, whose energy would otherwise degrade the TO-FO refinement and the final candidate scoring. After pre-compensation, the SOI is expected to concentrate its energy around bin $s_i$ of each symbol, whereas the energy of co-channel users with different TOs and FOs will typically concentrate elsewhere in the spectrum. We exploit this sparsity to isolate the SOI by retaining only a few bins around $s_i$, which also reduces the complexity of the subsequent steps. By \eqref{eq:expected_bin}, the allowed residuals (\fref{sec:fine_precomp}) move the expected peak of the SOI by at most $D$ bins. Accordingly, we retain the $N_\textnormal{b} = 2D + 1 = 7$ bins $\mathcal{B}_i = \{(s_i + u) \bmod N : |u| \leq D\}$, which leaves $N_\textnormal{p} N_\textnormal{b}$ of the $N_\textnormal{p} N$ coefficients to process. For $b \in \mathcal{B}_i$, we stack them across antennas into $\bmz_k^\textnormal{fd}[i, b] = [Z_k[1, i, b], \dots, Z_k[M, i, b]]^\Tran \in \opC^M$.

\subsubsection{Adaptive Beamforming}
\label{sec:fine_beamforming}

We finally form the signal on which the TO-FO refinement and the final candidate scoring operate by beamforming the retained coefficients with a per-symbol weight $\bmw_{k,i}$. On interference-inactive symbols, $\bmw_{k,i} = \bmw_{q_k}$, the codebook beam selected in the coarse stage. On interference-active symbols, $\bmw_{k,i} = \bar{\bR}_k^{-1} \bmw_{q_k} / (\bmw_{q_k}^\Herm \bar{\bR}_k^{-1} \bmw_{q_k})$, the minimum-variance distortionless response (MVDR) weight, which preserves unit gain along $\bmw_{q_k}$ while placing nulls on the interferers captured by $\bR_k$. Here, $\bar{\bR}_k = \bR_k + \varepsilon_k \bI_M$ is the diagonally loaded covariance, where $\varepsilon_k$ is the median eigenvalue of $\bR_k$. Since the median eigenvalue is unaffected by a dominant interferer, the loading preserves the null on the interferer while leaving components at or below $\varepsilon_k$, such as noise and weaker co-channel users, essentially unsuppressed, which protects the gain on the SOI when such users arrive from nearby directions. The beamformed coefficients are $z_k^\textnormal{bf}[i, b] = \bmw_{k,i}^\Herm\, \bmz_k^\textnormal{fd}[i, b]$. Stacking them and the vectors $\bmz_k^\textnormal{fd}[i, b]$ over all pairs $(i, b)$ yields the vector $\bmz_k^\textnormal{bf} \in \opC^{N_\textnormal{p} N_\textnormal{b}}$ and the matrix $\bZ_k^\textnormal{fd} \in \opC^{M \times N_\textnormal{p} N_\textnormal{b}}$, respectively, the latter of which we later use for channel estimation.

\subsubsection{TO-FO Refinement}
\label{sec:fine_refinement}

The beamformed vector $\bmz_k^\textnormal{bf}$ now holds the candidate's signal with most interference suppressed, but its TO and FO are known only on the integer grid of the coarse stage. We refine them to sub-sample and sub-bin precision by a matched-filter grid search, followed by quadratic interpolation of the grid peak and a Gauss--Newton step.

For a residual TO-FO hypothesis $(\tau, \nu)$, we compute the spectrum of the noise-free preamble with TO $\tau$ and FO $\nu$ as in \eqref{eq:dechirp_fft} and select the $N_\textnormal{b}$ SOI bins $\mathcal{B}_i$, yielding the frequency-domain template $\bms^\textnormal{fd}(\tau, \nu) \in \opC^{N_\textnormal{p} N_\textnormal{b}}$. To score the hypothesis, we use the normalized matched filter
\begin{align}
    \Lambda(\tau, \nu) = \frac{\left|\left(\bmz_k^\textnormal{bf}\right)^{\!\Herm} \! \bms^\textnormal{fd}(\tau, \nu)\right|^2}{\|\bmz_k^\textnormal{bf}\|^2\, \|\bms^\textnormal{fd}(\tau, \nu)\|^2},
    \label{eq:mf_fd}
\end{align}
i.e., the squared cosine similarity between $\bmz_k^\textnormal{bf}$ and the template.

We first evaluate $\Lambda$ on a grid $\mathcal{G}$ over the allowed residuals of $\pm 1.5$ samples and bins, with steps of $\delta_\tau / 2$ in TO and $\delta_\nu / 2$ in FO, where $\delta_\tau = 0.886$ samples and $\delta_\nu = 0.886 / N_\textnormal{p}$ bins are the 3\,dB mainlobe widths of the $N_\textnormal{p}$-symbol matched filter, and take the grid peak $(\tau_k^*, \nu_k^*) = \arg\max_{(\tau, \nu) \in \mathcal{G}} \Lambda(\tau, \nu)$.

Since the grid spacing is half a resolution cell, the maximum of $\Lambda$ generally falls between grid points, up to a quarter of a cell from the grid peak. As a first refinement, we exploit that $\Lambda$ is approximately quadratic around its maximum and fit the surface $q(\Delta\tau, \Delta\nu) = a_{\tau\tau}\Delta\tau^2 + a_{\nu\nu}\Delta\nu^2 + a_{\tau\nu}\Delta\tau\Delta\nu + b_\tau\Delta\tau + b_\nu\Delta\nu + \Lambda_0$ to the nine scores $\Lambda(\tau_k^* + \Delta\tau,\, \nu_k^* + \Delta\nu)$ with offsets $\Delta\tau \in \{0, \pm\delta_\tau/2\}$ and $\Delta\nu \in \{0, \pm\delta_\nu/2\}$ from the grid peak. With the least-squares (LS) estimates $\hat{a}_{\tau\tau}, \dots, \hat{\Lambda}_0$ of the six coefficients, the maximum's offset is estimated as
\begin{align}
    \begin{bmatrix} \Delta\hat{\tau} \\ \Delta\hat{\nu} \end{bmatrix} = - \begin{bmatrix} 2 \hat a_{\tau\tau} & \hat a_{\tau\nu} \\ \hat a_{\tau\nu} & 2 \hat a_{\nu\nu} \end{bmatrix}^{-1} \begin{bmatrix} \hat b_\tau \\ \hat b_\nu \end{bmatrix}.
    \label{eq:parabolic_peak}
\end{align}
We clamp each component of this offset to one grid step and keep it only if it does not decrease $\Lambda$.

Since the quadratic model is only approximate, we refine the interpolated estimate $\tilde{\bmtheta}_k = [\tau_k^* + \Delta\hat{\tau},\, \nu_k^* + \Delta\hat{\nu}]^\Tran$ one last time with a Gauss--Newton step. With $\bmtheta = [\tau, \nu]^\Tran$, maximizing \eqref{eq:mf_fd} is equivalent to the least-squares problem $\min_{\bmtheta,\, g \in \opC} \| \bmz_k^\textnormal{bf} - g\, \bms^\textnormal{fd}(\bmtheta) \|^2$,
 with optimal gain $\hat{g}(\bmtheta) = \bms^\textnormal{fd}(\bmtheta)^\Herm \bmz_k^\textnormal{bf} / \|\bms^\textnormal{fd}(\bmtheta)\|^2$. With $\tilde{\bms}_k = \bms^\textnormal{fd}(\tilde{\bmtheta}_k)$ and $\tilde{g}_k = \hat{g}(\tilde{\bmtheta}_k)$, the Gauss--Newton step then follows as
\begin{align}
    \hat{\bmtheta}_k = \tilde{\bmtheta}_k + \big(\mathrm{Re}\{\bJ^\Herm \bJ\}\big)^{-1} \mathrm{Re}\big\{\bJ^\Herm \big(\bmz_k^\textnormal{bf} - \tilde{g}_k\, \tilde{\bms}_k\big)\big\},
    \label{eq:gn_step}
\end{align}
where $\bJ = \tilde{g}_k \big(\bI_{N_\textnormal{p} N_\textnormal{b}} - \tilde{\bms}_k \tilde{\bms}_k^\Herm / \|\tilde{\bms}_k\|^2\big)\, \partial \bms^\textnormal{fd}(\tilde{\bmtheta}_k) / \partial \bmtheta^\Tran$ is the Jacobian of $\tilde{g}_k\, \bms^\textnormal{fd}(\bmtheta)$ at $\tilde{\bmtheta}_k$, projected onto the orthogonal complement of $\tilde{\bms}_k$. We obtain $\partial \bms^\textnormal{fd} / \partial \bmtheta^\Tran$ by automatic differentiation. We again clamp the update to one grid step from the grid peak and retain it only if it increases $\Lambda$. The final residuals are then given by $\hat{\bmtheta}_k = [\hat{\tau}_k, \hat{\nu}_k]^\Tran$, with the corresponding template $\hat{\bms}_k = \bms^\textnormal{fd}(\hat{\tau}_k, \hat{\nu}_k)$.

\subsubsection{Detection Scoring}
\label{sec:fine_scoring}

We decide whether the candidate is a user based on its score at the refined offsets, $\Lambda(\hat{\tau}_k, \hat{\nu}_k)$, which lies in $[0, 1]$ and thereby simplifies threshold calibration.\footnote{The normalization in \eqref{eq:mf_fd} is essential at high or widely spread SNRs. Without it, we found that false alarms induced by strong users score higher than weak users, so that no single threshold can separate the two effectively.} However, we do not rely on it alone, because a hypothesis on a ridge of a stronger user (Sec.~\ref{sec:coarse_peaks}) matches that user's symbols in one chirp direction and can still attain a score of up to $0.5$. A possible remedy is to score the two chirp directions separately through $2 \min\{\Lambda_\uparrow, \Lambda_\downarrow\}$, where $\Lambda_\uparrow$ and $\Lambda_\downarrow$ are computed as in \eqref{eq:mf_fd} with the template restricted to the up-chirp and down-chirp symbols, respectively. Yet this second score is also ambiguous, as an FO error of half a bin rotates the phase by $\pm\pi$ per symbol, so that the up-chirp and down-chirp symbols of the alternating preamble remain individually coherent but in antiphase, which only $\Lambda$ reveals. We therefore adopt the detection score
\begin{align}
    \Lambda_k^\textnormal{det} \,{=}\, \min\!\big\{\Lambda(\hat{\tau}_k,\hat{\nu}_k), 2\min\{\Lambda_\uparrow(\hat{\tau}_k,\hat{\nu}_k),\Lambda_\downarrow(\hat{\tau}_k,\hat{\nu}_k)\}\big\},
    \label{eq:detection_score}
\end{align}
which resolves both issues and sharpens the contrast between users and false candidates. We found that this helps the weak users at wide SNR spreads, and that fewer false detections are then subtracted from the received signal between windows (\fref{sec:fine_subtraction}). We declare the candidate a detection if $\Lambda_k^\textnormal{det} \geq \gamma_\textnormal{f}$, the fine detection threshold, and its refined offset does not lie on the boundary of $\mathcal{G}$.

\subsubsection{Channel Estimation}
\label{sec:fine_channel}

To complete a detection, we estimate the channel vector $\bmh_k$ of the user. To exclude the interference with minimal data loss, we decompose it as $\bmh_k = \bP_{k,\perp} \bmh_k + \bP_{k,\textnormal{I}} \bmh_k$ along the orthogonal subspaces from Sec.~\ref{sec:fine_covariance} and estimate the two components separately by LS. In the interference-free subspace, the interferer is absent by construction, so we use all $N_\textnormal{p}$ symbols. Conversely, in the interference subspace, we use only the interference-inactive symbols. Letting $\hat{\bms}_k^{0}$ denote $\hat{\bms}_k$ with the entries at interference-active symbols zeroed, this leads to the estimates
\begin{align}
    \hat{\bmh}_{k,\textnormal{free}} = \frac{\bP_{k,\perp}\, \bZ_k^\textnormal{fd}\, \hat{\bms}_k^*}{\|\hat{\bms}_k\|^2}, \quad \hat{\bmh}_{k,\textnormal{int}} = \frac{\bP_{k,\textnormal{I}}\, \bZ_k^\textnormal{fd}\, (\hat{\bms}_k^{0})^*}{\|\hat{\bms}_k^{0}\|^2},
    \label{eq:h_free}
\end{align}
where $\hat{\bmh}_{k,\textnormal{int}} = \bmzero$ if all symbols are interference-active. By orthogonality, the channel estimate is $\hat{\bmh}_k = \hat{\bmh}_{k,\textnormal{free}} + \hat{\bmh}_{k,\textnormal{int}}$.

We then append the detection to the set $\mathcal{D}_\ell$ as $\mathcal{D}_\ell \leftarrow \mathcal{D}_\ell \cup \{(\hat{\tau}_k^\textnormal{t}, \hat{\nu}_k^\textnormal{t}, \Lambda_k^\textnormal{det}, \hat{\bmh}_k)\}$, where $\hat{\tau}_k^\textnormal{t} = \hat{\tau}_k^\textnormal{c} + \hat{\tau}_k$ and $\hat{\nu}_k^\textnormal{t} = \hat{\nu}_k^\textnormal{c} + \hat{\nu}_k$ are the total TO and FO estimates relative to the $\ell$th window.

\subsubsection{Deduplication}
\label{sec:fine_dedup}

Once all candidates of the window are processed, we remove duplicate detections by greedy non-maximum suppression (NMS), which visits the detections in order of decreasing score and discards any detection whose TO and FO lie within one resolution cell, $\delta_\tau$ and $\delta_\nu$, of a previously retained one. We first apply NMS to $\mathcal{D}_\ell$, since several adjacent coarse candidates may lead to the same user, and then jointly to $\mathcal{D}_{\ell-1}$ and $\mathcal{D}_\ell$, so that a user detected in both overlapping windows is retained only in the set where it scores higher.

\subsubsection{Successive Interference Cancellation}
\label{sec:fine_subtraction}

Finally, we subtract the detections with $\Lambda_k^\textnormal{det} \geq \gamma_\textnormal{s}$ from the received signal $\bmy[n]$ in \eqref{eq:rx_signal} to improve the detection of weaker users in subsequent windows. We set the subtraction threshold to $\gamma_\textnormal{s} = 0.5$, stricter than $\gamma_\textnormal{f}$ across all considered scenarios in \fref{sec:results}, such that false detections are rarely subtracted.\footnote{In the worst case, $N_\textnormal{p} = 8$ at an equal user SNR of $-10$\,dB, only $0.05\%$ of the subtracted detections are false.} For each subtracted detection $k$, we reconstruct the user's signal as
\begin{align}
    \hat{\bmy}_k[n] = \hat{\bmh}_k \> p\!\left(\frac{n - \ell N - \hat{\tau}_k^\textnormal{t}}{\fs}\right) e^{j2\pi \hat{\nu}_k^\textnormal{t} (n - \ell N) / N},
    \label{eq:td_sic}
\end{align}
and the received signal is updated as $\bmy[n] \gets \bmy[n] - \hat{\bmy}_k[n]$.

\section{Simulation Results}
\label{sec:results}

We evaluate STAR-JDS and two baselines with Monte Carlo simulations under the LoS channel model of \fref{sec:system_model}. \fref{tbl:simulation_parameters} lists the parameters that apply to all simulated scenarios unless stated otherwise. In each trial, the preamble start time, azimuth, zenith, and FO of each user are drawn independently and uniformly from the listed ranges, with the azimuth measured from the array's broadside, and the phase of $\beta_k$ uniformly from $[0, 2\pi)$. The start times are such that every preamble, including the $12.25$-symbol LoRa preamble of the baselines, fits in the recording.

\begin{table}[tp]
\centering
\caption{Simulation parameters}
\label{tbl:simulation_parameters}
\footnotesize
\renewcommand{\arraystretch}{0.9}
\begin{tabular}{@{}l@{\hspace{\dimexpr2\tabcolsep-1pt}}l@{}}
\toprule
Parameter & Value \\
\midrule
Spreading factor SF & $7$ ($N = 128$) \\
Bandwidth $B = \fs$ & $125$\,kHz \\
Carrier frequency $f_\textnormal{c}$ & $868$\,MHz \\
STAR-JDS preamble length $N_\textnormal{p}$ & $8$ symbols \\
Array geometry & $4 \times 4$ URA ($M = 16$), $\lambda/2$ spacing \\
Beamforming codebook & $36$ beams, $25$\,dB Dolph--Chebyshev taper \\
Recording length & $22$ symbol periods \\
Preamble start time & $[1.375, 8.375]$ symbol periods \\
Azimuth, zenith & $[-70^\circ, 70^\circ]$, $[20^\circ, 160^\circ]$ \\
Frequency offset & $\pm 20$\,ppm of $f_\textnormal{c}$ ($\nu_\textnormal{max} = 18$ bins) \\
Subtraction threshold $\gamma_\textnormal{s}$ & $0.5$ \\
Interference rank $I_\textnormal{c}$ & $4$ \\
 Trials per scenario & $20{,}000$ \\
\bottomrule
\end{tabular}
\end{table}

\subsection{Baseline Receivers}
\label{sec:results_baselines}

We compare STAR-JDS against two multi-antenna LoRa receivers, both of which operate on the standard LoRa preamble of eight repeated up-chirps, two modulated up-chirps carrying the sync word, and a $2.25$-symbol down-chirp start-of-frame delimiter. The first baseline, \emph{beamspace LoRa} (B-LoRa), is our own extension of the conventional single-antenna LoRa receiver to an antenna array. It applies this receiver to each beam of the STAR-JDS codebook and merges the detections of all beams by NMS, with a tolerance of $\pm 1$ sample and $\pm 1$ bin. We model the conventional receiver on the open-source implementation of~\cite{Tapparel2020LoRaGNURadio}, so that it detects the preamble from its repeated up-chirps, verifies the sync word, and recovers TO and FO from the up- and down-chirp peaks. For sub-bin refinement, we choose Jacobsen's three-bin estimator~\cite{Jacobsen2007Frequency}. The second baseline, MaLoRaGW, is the uplink packet detector of the multi-antenna LoRa gateway proposed by Pirayesh et al.~\cite{Pirayesh2022MaLoRaGW}. MaLoRaGW projects the received signal onto the principal components of its spatial sample covariance and detects the preambles in each projected signal with its own procedure. We implement this procedure following~\cite{Pirayesh2022MaLoRaGW}, except that we use all $16$ antennas instead of the two of its prototype and, as a best case, always supply the oracle number of principal components to retain, i.e., the number of users whose preambles overlap the processed window, up to the number of antennas.

\subsection{Performance Metrics}

We characterize each receiver by its missed detection probability $P_\textnormal{MD}$, its false alarm rate $R_\textnormal{FA}$, and the accuracy of its TO, FO, and channel estimates. Detections are matched to users one-to-one, and a match requires the TO and FO of the detection to lie within $\pm 1$ sample ($8$\,\textmu s) and $\pm 1$ bin ($977$\,Hz) of the true values. Accordingly, $P_\textnormal{MD}$ is the fraction of users without a matched detection and $R_\textnormal{FA}$ the number of unmatched detections per detection step, i.e., per symbol period. We compare the receivers at $R_\textnormal{FA} = 10^{-2}$ and also report STAR-JDS at $R_\textnormal{FA} = 10^{-3}$. A baseline that produces too few false alarms to reach $R_\textnormal{FA} = 10^{-2}$ is reported at the highest rate it attains. For STAR-JDS, we set $\gamma_\textnormal{c}$ to the largest value at which the coarse stage attains its minimum $P_\textnormal{MD}$, so that this threshold costs no detection. We consider a matched detection to have a gross estimation error if either the estimated TO or the estimated FO differs from its true value by more than half a resolution cell (\fref{sec:fine_refinement}). If at least $10\%$ of users are detected, we report both the fraction of matched detections with a gross estimation error and the TO root-mean-square error (RMSE) in \textmu s, the FO RMSE in Hz, and the normalized mean squared error of the channel estimate (channel NMSE) in dB of matched detections without such an error. As a reference for STAR-JDS, we also report the Cram\'er--Rao bound (CRB) on the TO, FO, and channel estimation errors for a single user with the same preamble and SNR and no interferer. With unequal SNRs, we average this bound over the SNR distribution.

\begin{figure}[tp]
\centering
\includegraphics[width=0.985\columnwidth]{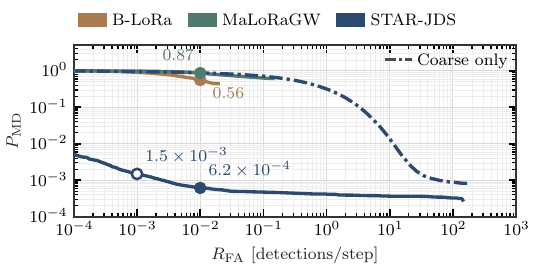}
\caption{ROC curves under the reference scenario. Dots mark the operating points at $R_\textnormal{FA} = 10^{-2}$, and the open circle marks STAR-JDS at $R_\textnormal{FA} = 10^{-3}$.}
\label{fig:roc_baseline}
\end{figure}

\subsection{Reference Scenario}
\label{sec:results_baseline}

We first evaluate a reference scenario, from which all other scenarios are derived. It comprises $K=16$ users at an SNR of $-15$\,dB and no interferer. We set $K_\textnormal{c}$ to the $99.9$th percentile of the number of users per beam when the $K$ users are distributed uniformly over the codebook beams, which yields $K_\textnormal{c} = 3$. \fref{fig:roc_baseline} reports the receiver operating characteristic (ROC) curves of the three receivers in this scenario. B-LoRa exploits the array gain across its $36$ beams but still misses more than half of the users, with $P_{\textnormal{MD}} = 0.56$ at $R_{\textnormal{FA}}=10^{-2}$. MaLoRaGW falls behind B-LoRa, with $P_{\textnormal{MD}} = 0.87$. Although its principal-component projection is designed to alleviate the near-far effect~\cite{Pirayesh2022MaLoRaGW}, in our equal-power LoS scenario each projected signal retains more interference from the other users than a simple fixed beam does. STAR-JDS achieves $P_{\textnormal{MD}} = 6.2\times 10^{-4}$ at the same $R_{\textnormal{FA}}$, almost three orders of magnitude below B-LoRa, and reduces the channel NMSE from $-11.6$\,dB to $-13.5$\,dB. Its coarse stage alone reaches $P_\textnormal{MD} = 0.88$ at this $R_\textnormal{FA}$, no better than the baselines, and attains low $P_\textnormal{MD}$ only at tens of false alarms per step. The fine stage, which rejects these false alarms, is thus what sets STAR-JDS apart. As listed in the column $K = 16$ of \fref{tbl:nmse_sweeps}, STAR-JDS roughly halves the TO and FO RMSEs of the baselines, and its gross errors are over two orders of magnitude rarer. Its estimates are also close to the CRB, within $1.2$\,dB in channel NMSE and a factor of $1.5$ in TO and FO RMSE.

\begin{figure*}[tp]
\centering
\captionsetup[subfloat]{captionskip=2pt}
\includegraphics[width=\textwidth]{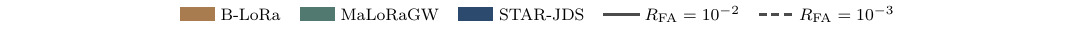}\\[-12pt]
{\captionsetup[subfloat]{margin={31.2pt,0pt}}\subfloat[Number of users]{\includegraphics{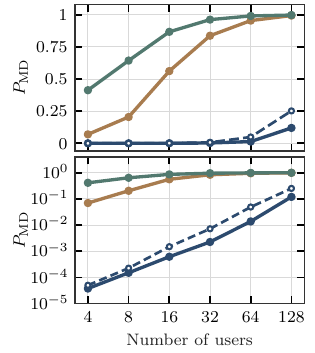}\label{fig:K_sweep}}}%
\subfloat[SNR spread]{\includegraphics{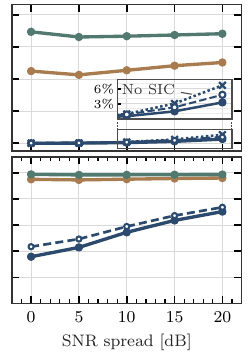}\label{fig:snr_range_sweep}}%
\subfloat[Wideband interferer INR]{\includegraphics{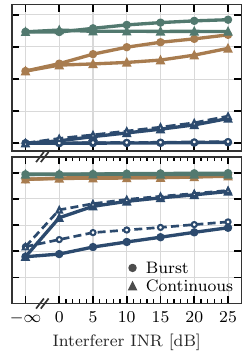}\label{fig:blocker_inr_sweep}}%
\subfloat[SNR and preamble length]{\includegraphics{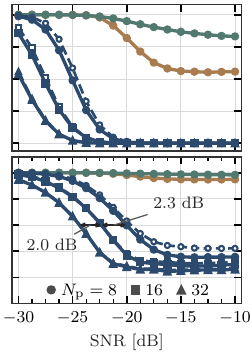}\label{fig:snr_preamble}}
\caption{Missed detection probability under varying operating conditions (a)--(c) and preamble lengths (d), on a linear (top) and a logarithmic (bottom) scale. In (b), the dotted curve is STAR-JDS without SIC, and the inset magnifies the spreads from $10$\,dB to $20$\,dB. Arrows mark the SNR separation at $P_\textnormal{MD} = 10^{-2}$.}
\label{fig:sweeps}
\end{figure*}

\subsection{Impact of Operating Conditions}
\label{sec:results_sweeps}

We then vary one parameter of the reference scenario at a time to assess how the receivers scale across lighter and harsher operating conditions, and where STAR-JDS starts to fail.

\newcommand{\crbspan}[1]{\multicolumn{6}{c}{\hspace{12pt}\leaders\hrule height 2.6pt depth -2.2pt\hfill\ #1\ \leaders\hrule height 2.6pt depth -2.2pt\hfill\hspace{12pt}}}
\begin{table*}[tp]
\centering
\caption{Estimation errors and gross-error rates at $R_{\textnormal{FA}}=10^{-2}$ under varying operating conditions}
\label{tbl:nmse_sweeps}
\footnotesize
\setlength{\tabcolsep}{1.5pt}
\renewcommand{\arraystretch}{0.87}
\setlength{\aboverulesep}{0.2ex}\setlength{\belowrulesep}{0.4ex}
\begin{tabular}{@{}ll@{\hspace{2.5pt}}*{6}{c}@{\hspace{3.5pt}}*{5}{c}@{\hspace{3.5pt}}*{6}{c}@{}}
\toprule
 & & \multicolumn{6}{c}{Number of users $K$} & \multicolumn{5}{c}{SNR spread [dB]} & \multicolumn{6}{c}{Burst interferer INR [dB]} \\
\cmidrule(r){3-8} \cmidrule(lr){9-13} \cmidrule(l){14-19}
 & & $4$ & $8$ & $16$ & $32$ & $64$ & $128$ & $0$ & $5$ & $10$ & $15$ & $20$ & $0$ & $5$ & $10$ & $15$ & $20$ & $25$ \\
\midrule
\multirow{2}{*}{\shortstack[l]{Channel\\NMSE [dB]}} & B-LoRa & $-12.7$ & $-12.2$ & $-11.6$ & $-10.4$ & -- & -- & $-11.6$ & $-13.4$ & $-15.3$ & $-16.8$ & $-17.7$ & $-11.4$ & $-10.9$ & $-10.1$ & $-8.3$ & $-5.3$ & $-1.1$ \\
 & MaLoRaGW & $-12.8$ & $-12.4$ & $-11.6$ & -- & -- & -- & $-11.6$ & $-13.7$ & $-15.3$ & $-16.2$ & $-16.8$ & $-11.3$ & $-10.6$ & -- & -- & -- & -- \\
 & STAR-JDS & $-14.1$ & $-13.9$ & $-13.5$ & $-12.7$ & $-11.5$ & $-8.8$ & $-13.5$ & $-15.1$ & $-15.9$ & $-15.7$ & $-14.5$ & $-13.1$ & $-13.0$ & $-13.1$ & $-13.1$ & $-12.8$ & $-12.0$ \\
 & CRB & \crbspan{$-14.7$} & $-14.7$ & $-17.0$ & $-18.8$ & $-20.2$ & $-21.4$ & \crbspan{$-14.7$} \\
\midrule
TO [\textmu s] & B-LoRa & $0.31$ & $0.32$ & $0.34$ & $0.38$ & -- & -- & $0.34$ & $0.26$ & $0.20$ & $0.16$ & $0.14$ & $0.35$ & $0.35$ & $0.35$ & $0.35$ & $0.36$ & $0.37$ \\
 & MaLoRaGW & $0.33$ & $0.36$ & $0.40$ & -- & -- & -- & $0.40$ & $0.29$ & $0.21$ & $0.17$ & $0.14$ & $0.40$ & $0.41$ & -- & -- & -- & -- \\
 & STAR-JDS & $0.18$ & $0.19$ & $0.20$ & $0.22$ & $0.26$ & $0.33$ & $0.20$ & $0.17$ & $0.15$ & $0.15$ & $0.16$ & $0.21$ & $0.21$ & $0.21$ & $0.21$ & $0.21$ & $0.21$ \\
 & CRB & \crbspan{$0.14$} & $0.14$ & $0.11$ & $0.09$ & $0.07$ & $0.06$ & \crbspan{$0.14$} \\
\midrule
FO [Hz] & B-LoRa & $4.7$ & $5.1$ & $5.6$ & $6.7$ & -- & -- & $5.6$ & $4.8$ & $4.0$ & $3.4$ & $3.1$ & $5.7$ & $6.0$ & $6.1$ & $6.2$ & $6.2$ & $6.4$ \\
 & MaLoRaGW & $4.7$ & $4.8$ & $5.0$ & -- & -- & -- & $5.0$ & $4.7$ & $4.6$ & $4.5$ & $4.4$ & $5.0$ & $5.1$ & -- & -- & -- & -- \\
 & STAR-JDS & $2.7$ & $2.8$ & $2.9$ & $3.2$ & $3.7$ & $4.6$ & $2.9$ & $2.4$ & $2.2$ & $2.1$ & $2.1$ & $3.1$ & $3.1$ & $3.1$ & $3.1$ & $3.1$ & $3.1$ \\
 & CRB & \crbspan{$2.1$} & $2.1$ & $1.6$ & $1.3$ & $1.1$ & $1.0$ & \crbspan{$2.1$} \\
\midrule
\multirow{2}{*}{\shortstack[l]{Gross error\\rate [\%]}} & B-LoRa & $0.15$ & $0.36$ & $0.70$ & $1.2$ & -- & -- & $0.70$ & $0.60$ & $0.48$ & $0.41$ & $0.35$ & $0.72$ & $0.75$ & $0.86$ & $0.96$ & $1.0$ & $1.1$ \\
 & MaLoRaGW & $0.08$ & $0.15$ & $0.31$ & -- & -- & -- & $0.31$ & $0.21$ & $0.19$ & $0.17$ & $0.13$ & $0.28$ & $0.31$ & -- & -- & -- & -- \\
 & STAR-JDS & $<\!0.01$ & $<\!0.01$ & $<\!0.01$ & $<\!0.01$ & $0.01$ & $0.03$ & $<\!0.01$ & $<\!0.01$ & $<\!0.01$ & $<\!0.01$ & $<\!0.01$ & $<\!0.01$ & $<\!0.01$ & $<\!0.01$ & $<\!0.01$ & $<\!0.01$ & $<\!0.01$ \\
\bottomrule
\end{tabular}
\\[3pt]
\parbox{\textwidth}{\centering\footnotesize Dashes mark receivers that detect fewer than $10\%$ of the users.}
\end{table*}

\subsubsection{Number of Users}
\label{sec:results_K}

We start by assessing how the receivers scale with the user load, sweeping the number of co-channel users $K$ from $4$ to $128$ (\fref{fig:sweeps}\subref{fig:K_sweep}, \fref{tbl:nmse_sweeps}). To preserve coverage as the load grows, in this sweep we scale the per-beam peak count with the rule of \fref{sec:results_baseline}, which gives $K_\textnormal{c} = 2, 3, 3, 5, 7, 10$ for $K = 4, 8, 16, 32, 64, 128$. The $P_\textnormal{MD}$ of STAR-JDS increases steadily with $K$, staying below $1\%$ up to $K=32$ and reaching $12\%$ at $K=128$. The stricter $R_\textnormal{FA} = 10^{-3}$ also keeps it below $1\%$ up to $K=32$. B-LoRa has no mechanism to separate users that share a beam, so it misses most users from $K = 16$ on and more than $80\%$ at $K = 32$. MaLoRaGW, whose principal-component projection retains more interference between the users than a fixed beam (\fref{sec:results_baseline}), misses even more users at every $K$. Spatial separation followed by conventional LoRa detection thus breaks down beyond light loads. Only STAR-JDS, which also separates the users in time and frequency, sustains higher loads, missing fewer users at $K = 128$ than B-LoRa at $K = 8$.

The estimation errors of all receivers grow with $K$, as the interference between the users increases. For STAR-JDS, the TO and FO RMSEs grow only moderately, by about a fifth between $K = 4$ and $K = 32$, and gross errors do not exceed $0.03\%$. Its gap to the CRB widens with the load, from $1.3$ times the bound in TO and FO RMSE and $0.6$\,dB in channel NMSE at $K = 4$ up to $2.4$ times and $5.9$\,dB at $K = 128$. Its channel NMSE degrades gradually up to $K = 64$ and more sharply at $K = 128$, where the combined energy of the users triggers the interference flag of \fref{sec:fine_flagging} on many symbols, leaving fewer symbols to estimate the channel within the interference subspace (\fref{sec:fine_channel}).

\subsubsection{SNR Spread}
\label{sec:results_snr_range}

Next, we assess how the receivers cope with the near-far effect, sweeping the SNR spread $\Delta_\textnormal{SNR}$ from $0$\,dB to $20$\,dB by drawing the SNR of each user in dB uniformly from $[-15,\, -15 + \Delta_\textnormal{SNR}]$ (\fref{fig:sweeps}\subref{fig:snr_range_sweep}, \fref{tbl:nmse_sweeps}). The $P_\textnormal{MD}$ of STAR-JDS rises with the spread, staying below $1\%$ up to $10$\,dB and reaching $3.3\%$ at $20$\,dB, as the strongest users increasingly mask the weakest ones. The SIC of \fref{sec:fine_subtraction} counters this masking, and its benefit grows with the spread. Without it, $P_\textnormal{MD}$ is up to twice as high, as the inset shows. The stricter $R_\textnormal{FA} = 10^{-3}$ costs at most $1.5$ percentage points of $P_\textnormal{MD}$ (from $3.3\%$ to $4.8\%$ at $20$\,dB). STAR-JDS thus remains the only receiver that detects most users; B-LoRa and MaLoRaGW miss more than half of them at every spread. Beyond a spread of $10$\,dB, however, STAR-JDS no longer detects the weakest users reliably, missing $11\%$ of those with an SNR below $-10$\,dB at a spread of $20$\,dB.

The estimation errors of the baselines decrease with the spread, since the detected users are stronger on average. Those of STAR-JDS decrease only up to $10$\,dB. Beyond it, its TO and FO RMSEs level off and its channel NMSE degrades, reaching $-14.5$\,dB at a $20$\,dB spread, because the stronger users impair the estimates of the weakest ones, which dominate these averages. Specifically, for the users between $-15$\,dB and $-10$\,dB, widening the spread from $5$\,dB to $20$\,dB raises the TO RMSE from $0.17$\,\textmu s to $0.25$\,\textmu s and the channel NMSE from $-15.1$\,dB to $-10.0$\,dB. Without SIC, the degradation is even more severe, reaching $0.30$\,\textmu s and $-8.1$\,dB.

\subsubsection{Wideband Interferer INR}
\label{sec:results_blocker_inr}

We then assess how the receivers cope with wideband interference by adding one interferer to the reference scenario, with azimuth and zenith drawn as those of the users, and sweeping its INR from $0$\,dB to $25$\,dB (\fref{fig:sweeps}\subref{fig:blocker_inr_sweep}, \fref{tbl:nmse_sweeps}). The interferer is either a burst of two symbol periods at a random time during the reception of the preambles or active over the whole recording. With the burst, the $P_\textnormal{MD}$ of STAR-JDS stays below $1\%$ at every INR, as the adaptive beamforming on the flagged symbols suppresses the interferer. The continuous interferer is far more demanding, since every symbol must then be recovered by adaptive beamforming, and $P_\textnormal{MD}$ rises from $1.9\%$ to $19\%$. The stricter $R_\textnormal{FA} = 10^{-3}$ costs little in both cases, raising $P_\textnormal{MD}$ by at most $0.5\%$ with the burst and $1.9\%$ with the continuous interferer. B-LoRa, with passive spatial separation but no adaptive null or per-symbol gating, misses $61\%$ to $84\%$ of the users, and MaLoRaGW $87\%$ to $96\%$. Unlike STAR-JDS, both are affected most by the burst, which produces more false alarms as the INR grows and thereby raises their detection thresholds. STAR-JDS thus remains the only receiver that detects most users, even with a continuous interferer $40$\,dB stronger than each user.

The estimation errors of STAR-JDS are practically independent of the INR, since only the interference-inactive symbols contribute to the channel estimate within the interference subspace. The channel NMSE of B-LoRa, in contrast, degrades by $10$\,dB over the sweep, because its time-domain matched filter integrates the interferer into the estimate.

\subsection{SNR Scaling with the Preamble Length}
\label{sec:results_snr_preamble}

Finally, we assess how the SNR required by STAR-JDS scales with the preamble length, sweeping the SNR of the $K = 16$ users for $N_\textnormal{p} = 8$, $16$, and $32$, with the recording extended accordingly (\fref{fig:sweeps}\subref{fig:snr_preamble}). With $N_\textnormal{p} = 8$, STAR-JDS attains $P_\textnormal{MD} = 10^{-2}$ at $-20$\,dB, whereas the baselines, shown for reference, miss more than half of the users at every SNR. Doubling the preamble length lowers the required SNR by about $2$\,dB, short of the $3$\,dB expected from coherent integration. This loss stems mainly from the coarse stage, which combines the symbols non-coherently in \eqref{eq:score}. Of the users missed at $P_\textnormal{MD} = 10^{-2}$, $67\%$ have no coarse candidate with $N_\textnormal{p} = 8$ and more than $80\%$ have none with the longer preambles, whereas the remaining ones have a candidate that the fine stage rejects. The stricter $R_\textnormal{FA} = 10^{-3}$ costs $0.4$\,dB with $N_\textnormal{p} = 8$ but less than $0.03$\,dB with the longer preambles. With a longer preamble, a false candidate must match the template over more symbols, so the threshold $\gamma_\textnormal{f}$ for a given $R_\textnormal{FA}$ roughly halves per doubling and falls further below the scores of the users, which are unaffected. Above $-15$\,dB, $P_\textnormal{MD}$ levels off between $2 \times 10^{-4}$ and $6 \times 10^{-4}$, limited by the interference between the users. A longer preamble thus helps mainly below this SNR.

\section{Conclusions}
\label{sec:conclusions}

We have presented STAR-JDS, a multi-antenna CSS framework for grant-free, multi-user detection and synchronization at ultra-low SNR. We structure it as a fast coarse stage that screens beam, time-offset, and frequency-offset hypotheses, followed by a fine stage that confirms the genuine users among the resulting candidates, refines their offsets, and estimates their channels, with per-symbol adaptive beamforming to suppress wideband interference. The proposed preamble and algorithm operate in regimes where today's LPWANs and existing multi-antenna approaches cannot scale, offering a promising path for the next generation of grant-free, multi-user, low-power wireless. An over-the-air, real-time validation of STAR-JDS and the quantification of its overall complexity are left for future work.

\balance

\bibliographystyle{IEEEtran}
\bibliography{main}

\end{document}